*Working Paper*

# Beyond the Bargain: Status Orientation, Decision Agency, and Consumer Haggling Frequency

**Shawn Berry, DBA[1]***

**December 29, 2026**

[1]William Howard Taft University, Lakewood CO, USA

*Correspondence: shawnpberry@gmail.com

**Keywords: consumer haggling; retail negotiation; status orientation; decision agency; price attitudes; ordinal modelling**

## Abstract

Consumer haggling involves active participation in price formation but may reflect more than a desire to reduce expenditure. This exploratory secondary analysis of a screened February 2025 U.S. Clickworker survey ($N = 338$) distinguishes economic attitudes from status orientation and perceived decision agency. Ordinal confirmatory factor analysis using weighted least squares mean- and variance-adjusted estimation (WLSMV) supports a six-indicator, two-factor solution (scaled $\chi^2(8) = 13.41$, $p = .098$; robust CFI = .992; robust RMSEA = .042). A three-factor alternative treating saving, coupons and price importance as a common reflective factor exhibits weaker measurement quality.

In the covariate-adjusted model, status orientation ($\beta = .243$), perceived decision agency ($\beta = .199$) and coupon importance ($\beta = .158$) are positively associated with haggling frequency after false discovery rate correction. The model explains 19.6% of latent-response variance. Repeated five-fold cross-validation of the fixed latent WLSMV specification yields a 2.7% improvement in ranked probability score over an intercept-only model, with an uncertainty interval spanning zero. Four latent-by-observed interaction tests provide no statistically reliable moderation evidence. The estimated probability of frequent haggling is 16.8% for a low-status/low-agency profile and 46.0% for a high-status/high-agency profile. Ordinal validity analyses distinguish decision agency from willingness to take risks and preferred decision speed. Findings support a multidimensional explanation of reported negotiation frequency, but not causal mechanisms, observed concessions or individual predictive deployment.

## 1. Introduction and research contribution

Haggling is a distinctive retail behavior because consumers attempt to influence the terms of exchange rather than simply evaluating a posted price. It may occur alongside deal seeking, but an opportunity to negotiate, an inclination to initiate negotiation, the conduct of the exchange, and the ultimate concession are different phenomena. Recent studies of advertised discounts, salesperson interactions, algorithmic counterparts and hedonic bargaining experiences establish that this distinction matters for pricing and retail service design (Jindal, 2022; Thomas et al., 2023; Ramón-Jerónimo et al., 2024; Shen & Jin, 2024; Kwon & Kwon, 2026).

This study asks whether general status orientation and perceived decision agency covary with self-reported haggling frequency above and beyond distinct economic attitudes, previous purchasing experience, and observed respondent characteristics. Earlier studies, including Dawra et al. (2015) and Ramón-Jerónimo et al. (2024), already distinguish economic and noneconomic aspects of bargaining. The novel contribution here is narrower: a joint assessment of these particular status and agency indicators and separately measured economic attitudes in a U.S. survey, with ordinal measurement comparisons, an adjusted latent structural model, robust incremental tests, and internal probability prediction. The analysis does not claim that the constructs are newly established scales, that these dimensions have never been studied together, or that the results independently replicate findings from the earlier papers using this survey.

## 2. Literature review

### 2.1 Haggling as consumer participation in retail pricing

Haggling differs from passive acquisition of a posted-price discount: it entails consumer participation in the exchange through an attempt to influence price or the terms of a deal. Kwon and Kwon (2026) conceptualize haggling as an agentic interaction with the seller, using interviews with young Korean consumers to distinguish ways in which conflict and persuasion shape the bargaining process. Their account suggests that a consumer can seek influence, not merely a lower numerical price. The present study extends this line of inquiry in a complementary direction by examining individual differences in the frequency of attempted negotiation among U.S. respondents. It does not measure bargaining strategies, interactional processes or success.

Retail research also establishes the importance of the customer–salesperson encounter. Gillison et al. (2014) examine customer bargaining in retail stores, including antecedents and consequences from the customer perspective. Alavi et al. (2016) demonstrate in automobile retail that salespeople’s ability to identify customer price importance is relevant to negotiation performance. Holmes et al. (2017) analyze negotiation outcomes in automotive retail through customer persuasion knowledge and salesperson negotiation strategies. Whereas these studies illuminate retail contexts and interactional outcomes, the survey used here addresses consumers’ general propensity to attempt negotiation across unspecified purchasing settings. Opportunity to negotiate is therefore an unmeasured contextual influence.

Contemporary negotiation research emphasizes that consumer initiative is jointly shaped by retail conditions and the counterpart. Jindal (2022) combines durable-goods retail data with a laboratory experiment and shows that a larger perceived initial discount can decrease the negotiated discount partly by reducing consumers’ likelihood of initiating negotiation. This implies that attraction to a posted bargain and willingness to request an additional concession are not equivalent. Thomas et al. (2023) investigate consumer apprehension about negotiations and show that a salesperson’s prior favor request can improve expected deal perceptions through how consumers interpret the salesperson’s motives. Both studies locate negotiation behavior in the interaction, rather than solely in stable consumer preferences.

Shen and Jin (2024) report across five studies that consumers modify their counteroffers less aggressively when dealing with algorithms than with human counterparts, an association they attribute to beliefs about algorithmic accuracy, with socioeconomic differences in the response. The study concerns counteroffer behavior, not the general frequency of negotiation. It nevertheless illustrates the importance of perceived ability to influence the exchange. At the level of fixed-price retail environments, Doucé et al. (2022) find that price cuts can affect store evaluations differently depending on store differentiation and familiarity. Their research concerns bargains rather than haggling itself; it is relevant because the symbolic and experiential value of a retail environment can qualify consumers’ reactions to economic incentives. The present survey does not record seller type, algorithmic interface, advertised discounts, product-specific bargaining opportunities, or store atmosphere.

### 2.2 Economic motives and the distinction between deal seeking and bargaining

A conventional economic interpretation emphasizes a reduction in expenditure. Yet price-related attitudes are distinct, and their effects depend on the behavior examined. Lichtenstein et al. (1993) differentiate dimensions of price perception and relate them to observed and reported marketplace responses. Coupon interest, the personal importance of saving, and the importance attached to product price need not describe one homogeneous disposition. A coupon may provide a discount without requiring interpersonal negotiation; conversely a consumer may negotiate a high-value purchase while placing substantial weight on nonprice features.

Schindler (1998) shows that perceived personal responsibility for obtaining a discount can generate smart-shopper feelings. Such evidence supports distinguishing the financial outcome from the consumer’s experience of achieving a deal. Nevertheless, the current coupon item is an importance rating, not a measure of coupon redemption or the satisfaction produced by negotiating. The economic-attitudes block is thus interpreted at the item level rather than as a validated measure of bargaining motivation.

Prior evidence gives particular reason not to aggregate all economic measures. Dawra et al. (2015) develop separate deal-prone and bargaining-prone orientations in an Indian consumer sample; they identify play orientation as a differentiating characteristic alongside value consciousness and price knowledge. Ramón-Jerónimo et al. (2024) analyze consumers in Austria, Brazil and Italy and find that hedonic fulfillment helps explain bargaining intentions, with satisfaction with bargaining outcomes playing a mediating role. These studies provide direct evidence that nonmonetary elements can accompany economic considerations, but their constructs and outcomes are not identical to the current frequency measure. Bhattacharya and Dugar (2023), using a marketplace field experiment, further show that the way a buyer frames a discount request affects negotiated payoffs; these experimental results address tactics and realized outcomes conditional on an encounter, not general frequency.

Economic orientation is therefore represented here by three observed attitudes: the importance of saving money, the importance of coupons, and the importance of price. A lower expected expenditure might encourage a request for a discount, while the time, effort, and social costs of negotiating may discourage it. Coupon importance may be associated with active deal involvement, yet redeeming a coupon is not necessarily interpersonal bargaining, and coupons can also substitute for it. The degree to which these specific attitudes share variance or have positive associations with haggling is an empirical question, not an assumption. Their joint predictive contribution should also be distinguished from the reliability of a single reflective scale.

## 2.3 Status orientation and the interpersonal aspect of bargaining

Jones et al. (1997) identify nonfinancial motivations for price haggling, including achievement, affiliation and dominance. Their work provides a substantive reason to investigate haggling beyond the amount saved. Separately, Eastman et al. (1999) develop and validate a scale of status consumption, locating status-related judgments within consumer behavior. The current measures of the importance of social status, showing off and trendiness are consistent with a broad status-oriented consumption construct, but are not the validated Eastman et al. scale. The proposed relationship is that individuals who attach importance to social standing and self-presentation may also perceive negotiation as an opportunity for agency or accomplishment. That mechanism is plausible but remains unobserved: public status display and private negotiation may also operate independently.

Status-oriented consumption refers to the importance attached to the social meaning of purchasing and displaying goods, rather than a demonstrated bargaining objective. Han et al. (2010) show that luxury-brand prominence can serve different signaling functions depending on consumers’ wealth and need for status. A potential extension to bargaining is that favorable negotiated terms could provide an occasion for feelings of achievement, influence, or distinction, especially when the buyer interprets negotiation as a contest or skilled social interaction (Jones et al., 1997; Schindler, 1998). This proposed mechanism is not observed in the survey. An opposing mechanism is equally conceivable: overt requests for discounts might conflict with the image a status-oriented consumer wishes to project in some stores. The expected association is thus conditional on social meaning and opportunity, and a positive coefficient is not evidence that respondents negotiated specifically to signal status.

## 2.4 Perceived decision agency

Bearden et al. (2001) conceptualize consumer self-confidence as multidimensional, distinguishing consumers’ confidence in several aspects of marketplace functioning. A self-rating of general decisional ability, money-wise self-perception and optimism cannot substitute for the validated consumer self-confidence scale or negotiation self-efficacy. Taken together, these indicators offer a provisional index of perceived decision agency. Confidence and positive self-evaluation may accompany a willingness to initiate interpersonal requests and manage resistance (Kwon & Kwon, 2026), but repeated negotiation experience could itself foster confidence. The cross-sectional design cannot determine which direction is operative.

Self-efficacy theory relates beliefs about one’s capabilities to the likelihood of initiating an action and persisting when it is challenging (Bandura, 1977). General decision competence and a perception of being money-wise may be associated with a willingness to make and sustain a request, while optimism may relate to expectations of a favorable outcome. However, self-efficacy is task-specific, and none of the present items measures negotiation skill, bargaining self-efficacy, or actual consumer empowerment. An individual may overestimate competence or be unwilling to negotiate in a particular retail situation. The distinction is reinforced by contemporary research on apprehension about negotiations and reliance on perceived counterpart accuracy (Thomas et al., 2023; Shen & Jin, 2024).

The agency construct also differs conceptually from willingness to accept uncertain outcomes and preferred speed of choosing. An individual can consider themselves capable of making decisions while being reluctant to accept risk or preferring deliberation; a rapid choice need not indicate confidence or competence. The survey asks about general willingness to take risks across decisions and preferred speed of purchase decisions, whereas perceived agency comprises self-assessed decision ability, money-wise self-perception and optimism. These distinctions motivate an ordinal test of whether risk and speed can be absorbed into the agency factor, supplemented by their conditional associations with haggling.

## 2.5 Integrating the economic, status-oriented, and agentic perspectives

The economic dimension concerns the anticipated financial value of engaging with price; the status-oriented dimension concerns symbolic consumption orientation and possible social or self-evaluative rewards; and the agentic dimension concerns general perceived capacity to act. They are conceptually separable but need not be empirically orthogonal. An economic gain can be salient to a status-oriented or confident consumer, and achieving a concession may generate perceived competence or enjoyment. Conversely, a consumer may care about price yet avoid negotiation altogether. A model that treats the psychological constructs as distinct, correlated latent dimensions and economic attitudes as individually observed predictors can test whether their associations persist when considered together.

This framework integrates the process-oriented account of participative pricing (Kwon & Kwon, 2026) with established status and self-confidence research (Eastman et al., 1999; Bearden et al., 2001). It does not identify a universal bargaining mechanism. Future experiments should independently manipulate opportunity to negotiate and monetary benefit while measuring status salience, negotiation self-efficacy and social-evaluative concerns, then record negotiation initiation and outcomes. That design would test whether the proposed dimensions represent distinct motives, antecedent self-perceptions, or consequences of previous marketplace experiences.

## 2.6 Research questions and analytical framework

RQ1: Do the status, perceived agency and economic-attitude items exhibit coherent and distinguishable ordinal measurement properties? RQ2: Are status orientation and perceived decision agency positively associated with ordinal haggling frequency after accounting for observed covariates? RQ3: Do these latent dimensions and the individual economic attitudes provide unique incremental explanatory information? RQ4: How much held-out ordered-category prediction improves when these dimensions are added to simpler candidate models? RQ5: Do income or purchase experience moderate the focal psychological associations, and are agency, risk willingness and decision speed empirically distinguishable?

The directional expectations were formulated after initial examination of this dataset and are exploratory theory-guided propositions rather than preregistered hypotheses. Figure 1 presents the conceptual framework.

**Figure 1**
*Conceptual framework for consumer haggling frequency*

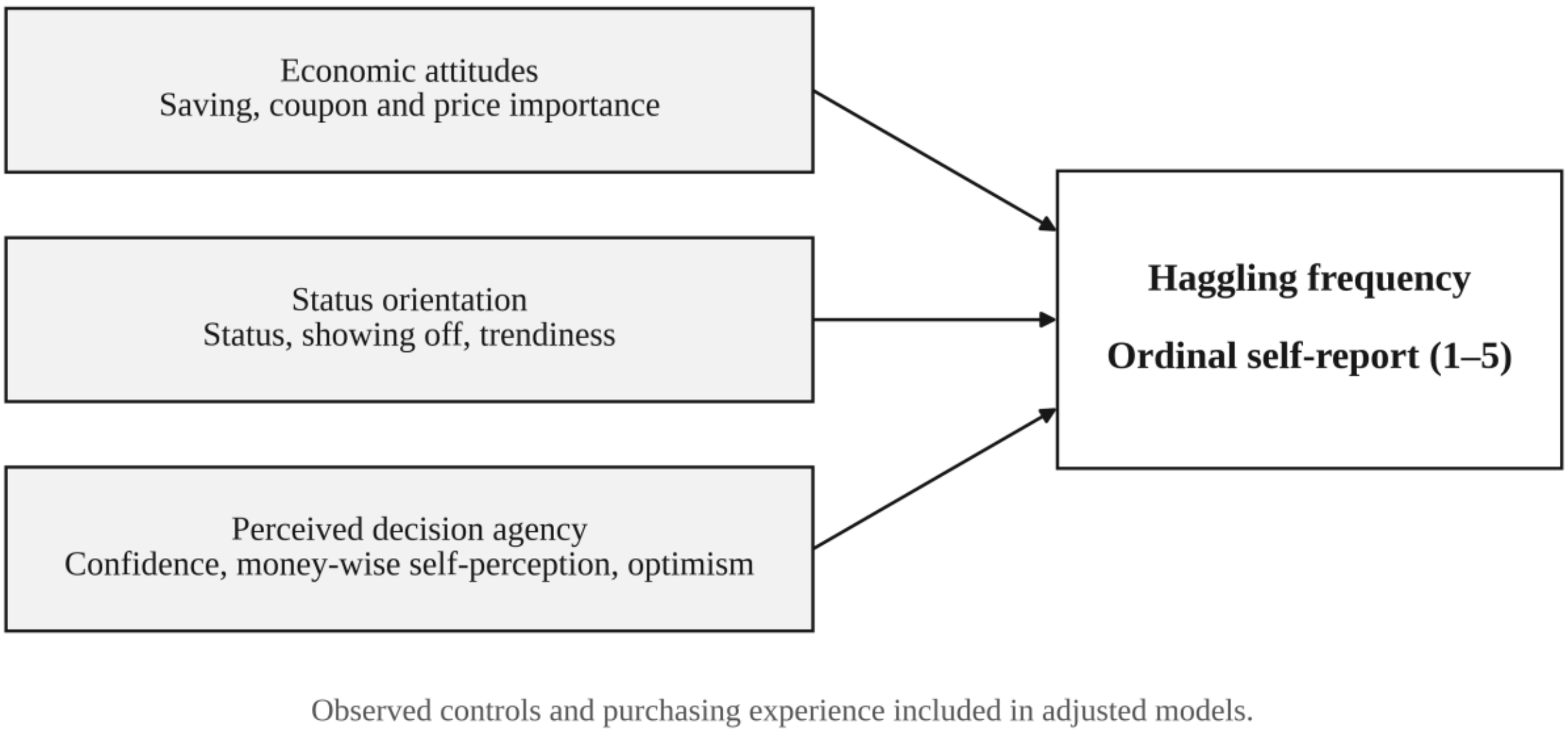

*Note.* The associations are specified in the regression model, not as established causal paths. Opportunity to negotiate, counterpart behavior and negotiation outcomes are not measured.

## 3. Methodology

The underlying U.S. Clickworker survey was conducted from February 21 to 26, 2025, as independent research; respondents provided informed consent and were compensated US$5 upon completion. In the historical cleaned file, 351 linked records remained; the subsequent reconciliation excluded six repeated-ID submissions and seven records with invalid confirmation codes, leaving 338 complete cases. A stricter identifier-agreement subset ($N = 314$) is used in sensitivity analysis. All primary analysis variables are complete. The survey is a nonprobability platform sample, and its recruitment denominator is not recoverable from the analytical workbook.

The outcome item asks how often respondents haggle or try to negotiate a deal or price, coded from definitely seldom (1) to definitely often (5). Decision confidence measures self-assessed general decision-making ability; the corrected money-wise coding and positively keyed optimism item are used. Risk willingness means higher willingness to take risks, not higher aversion. Corrected weighted purchase history captures breadth and complexity under the investigator-defined scoring rubric; it does not establish negotiation opportunities. Price-estimation error measures are intentionally excluded because the present outcome is negotiation frequency. Table 1 summarizes the distribution of the five ordered haggling-frequency categories before modelling.

**Table 1**
*Distribution of haggling frequency*

| Response | n | % |
| --- | ---: | ---: |
| Definitely seldom | 92 | 27.2 |
| Somewhat seldom | 91 | 26.9 |
| Neither often nor seldom | 56 | 16.6 |
| Somewhat often | 71 | 21.0 |
| Definitely often | 28 | 8.3 |

*Note.* $N = 338$. Mean = 2.56; SD = 1.31. Respondents selecting 4 or 5: 99 (29.3%).

As shown in Table 1, 183 respondents (54.1%) report haggling somewhat or definitely seldom, while 99 (29.3%) report haggling somewhat or definitely often. Frequent haggling is therefore a minority response in this sample, although all five ordered categories are populated.

The sample is predominantly female (239/338, 70.7%; male $n = 98$, nonbinary $n = 1$), with 38.2% aged 35–44 and 44.1% reporting annual respondent income under US$30,000. The primary adjustment includes 11 covariates: age, education and income as ordered scores; employment security; corrected weighted purchase experience; and six region indicators (Middle Atlantic reference). The three economic attitudes enter as separate observed predictors. Gender is omitted from the main model because one nonbinary respondent cannot support a separate regression indicator; a sensitivity fit retains 337 female/male respondents and includes gender. No person is excluded from the primary analysis because of gender.

### 3.1 Data provenance, related reports, and sample overlap

The present study is a secondary analysis of the same February 2025 survey previously used in two publicly disseminated working papers and in a separate confidence/price-accuracy manuscript. The original price-perception preprint reports $N = 351$ and includes haggling among predictors of price-estimation error (Berry, 2025b). The present 338-case master is a reconciled subset of the 351 linked historical records. The consumer-regret preprint reports $N = 338$, uses four status indicators and the same three decision-agency items, and includes haggling frequency as an explanatory covariate in the regret model (Berry, 2025a, Table 5). The sample and item overlap with that study are substantial; exact person-by-person equivalence to the regret paper cannot be certified from its public manuscript alone. The separate confidence/price-accuracy working draft also uses the reconciled $N = 338$ survey cohort (Berry, 2026). Table 2 documents the overlapping respondent cohorts and measures, and distinguishes each earlier study’s primary outcome from the present negotiation-focused question.

**Table 2**
*Related analyses of the shared February 2025 survey*

| Related report | N | Primary outcome / shared material | Present study’s distinct question |
| --- | --- | --- | --- |
| Berry (2025b)<br>Price-perception error | 351 | Price-estimation error (13 tasks); haggling among candidate predictors. | Haggling frequency is the outcome; no price-error outcome. |
| Berry (2025a)<br>Consumer regret | 338 | Regret frequency; status and agency indicators overlap; haggling as covariate. | Status and agency, conditional on economic attitudes, associated with negotiation frequency. |
| Berry (2026)<br>Confidence/price accuracy | 338 | Decision confidence, risk willingness, price accuracy; decision self-appraisals and cohort shared. | Distinct response and negotiation theory; formal ordinal measurement and structural model. |
| Present study | 338 | Reconciled survey subset; haggler, six latent-factor indicators, economic items and controls. | Independent research question, not independent respondent sample. |

As Table 2 makes clear, the present paper does not present the measures or sample as independent discoveries or replications. Its independent contribution is the bargaining-specific research question, the ordinal haggling outcome, the direct comparison of separable economic and psychological predictors, and the formal covariate-adjusted latent specification. The related reports and shared data source are disclosed here; the related manuscripts will be made available to editors upon request. No identical primary outcome, original price-estimation results, or regret-model results are republished here.

The analytical sequence comprises initial item screening and limited-information correlation-moment models; formal ordinal confirmatory factor analysis (CFA) and WLSMV structural equation modelling (SEM); complementary composite-score proportional-odds regressions and HC3 tests; nested cross-validation of candidate composite-score prediction models; fixed-specification WLSMV cross-validation, focused moderation tests, and model-based probability contrasts.

### 3.2 Ordinal measurement and structural estimation

All six retained indicators and the five-category haggling outcome are declared ordered variables. WLSMV models are estimated in R 4.5.0 using lavaan 0.6-19 (Rosseel, 2012), parameterization = delta, with diagonally weighted least squares for point estimation, a full asymptotic covariance matrix for robust sandwich standard errors, and the scaled-and-shifted mean- and variance-adjusted test statistic (Flora & Curran, 2004; Li, 2016). Underlying response variables are modelled with normal/probit thresholds; the four outcome thresholds and available item thresholds are estimated rather than assuming equal response intervals. Latent factor variances are set to one in unadjusted CFA/SEM, and residual factor variances are set to one in adjusted SEM (std.lv = TRUE). All measurement loadings are free except in the explicitly equality-constrained sensitivity model. No correlated measurement errors are added to improve fit.

First, one- and two-factor models using the identical six retained indicators and one- and three-factor models using the same nine candidate indicators are estimated. The two-factor equal-loading restriction is tested using a robust nested difference test. For the unadjusted models, report scaled $\chi^2$, CFI, TLI and RMSEA, SRMR, and where available the distinct categorical-corrected robust CFI, TLI and RMSEA (Savalei, 2021). Fit indices are interpreted collectively rather than as mechanical acceptance rules; competing item sets have different moments and are not treated as directly nested. Standardized loadings, model-implied omega, AVE, latent correlations and residual diagnostics complement global fit assessment.

In the adjusted structural model, the three economic scores and 11 controls are treated as fixed exogenous observed predictors. All 14 predictors enter the regressions of each latent factor as well as the ordinal haggling response (conditional.x = TRUE, fixed.x = TRUE). A residual covariance between the two factors is freely estimated. The observed economic, demographic-score, employment and experience inputs are standardized within the analysis sample; the region indicators retain binary coding. This conditional specification models the focal association while accounting for relationships between the factors and the covariates, rather than assuming factor–covariate independence. Standardized coefficients (std.all) are reported with robust delta-method confidence intervals; unstandardized probit coefficients and robust SEs test the null hypothesis. They should not be interpreted as odds ratios or causal effects.

Four direct-path restrictions are evaluated against the identical, unconstrained adjusted model: status alone, agency alone, all three economic items jointly, and status and agency jointly. In each restriction, the fixed covariates remain in both factor regressions and the other outcome paths remain free. Robust Wald tests use the estimated robust parameter covariance. Satorra (2000) scaled-and-shifted difference tests (lavaan’s lavTestLRT, method = satorra.2000, A.method = delta) account for the scaling/shift rather than subtracting mean-and-variance adjusted $\chi^2$ statistics. Benjamini–Hochberg q-values are computed over 16 direct haggling slope tests and separately over four block comparisons for each test procedure (Benjamini & Hochberg, 1995); these overlapping exploratory families do not correct for the earlier data-driven topic and item discovery. Six additional adjusted models examine the stricter identifier subset, gender adjustment, unweighted purchasing breadth, categorical demographic adjustment, risk willingness and decision speed, and the original four-item status scale.

### 3.3 Held-out ordinal prediction, focused moderation, and practical effect sizes

The previously specified adjusted two-factor WLSMV model and unadjusted two-factor WLSMV model are evaluated by three repetitions of outcome-stratified five-fold cross-validation (seed 20261228, 15 held-out folds; 267–272 training and 66–71 test observations). In every training fold, numerical covariates are standardized using only training means and sample standard deviations, and all free model parameters, including ordinal thresholds and factor regressions, are re-estimated. The fixed model specifications do not undergo penalty or model selection, so an inner selection loop is unnecessary. This validation supplements, rather than replaces, the earlier nested composite-score analysis. Indicator discovery and specification development occurred on the full survey before this validation, an important remaining source of optimism.

For each test respondent, category probabilities are calculated from the fitted ordinal-probit model without using that respondent’s haggling response. Under the fitted conditional normal latent model, the posterior distribution of the two factors is proportional to their conditional normal density given exogenous covariates, multiplied by the likelihood of the six observed ordinal indicator responses. The probabilities for haggling categories 1–5 are obtained by integrating the corresponding threshold probabilities over that distribution using product Gauss–Hermite quadrature (48 nodes per dimension for the adjusted model; 32 for the unadjusted model). This integrates uncertainty about the factors instead of plugging in a single factor score. Conditional factor means, covariances, ordered thresholds and residual variances are obtained from the training WLSMV fit. Numerical convergence is checked by comparing 32- and 48-node adjusted predictions.

Comparators are the empirical training-category frequencies (intercept-only), a covariates-only maximum-likelihood cumulative probit, and the adjusted WLSMV model marginalized over the factor distribution given X alone, withholding the six indicator responses. The last two are nearly equivalent under this conditional normal specification. The primary scoring rule is the normalized ranked probability score (RPS), the average squared difference between the four predictive cumulative probabilities and their observed cumulative indicators (0 = perfect; lower values are better). Log loss, absolute error of the expected category, modal-category accuracy, Brier score for frequent haggling (categories 4 or 5), and calibration supplement RPS (Gneiting & Raftery, 2007). All metrics are computed on held-out cases. Paired fold RPS differences use an approximate corrected repeated-CV t interval with variance multiplier 1/15 +

1/4 to acknowledge overlapping training samples (Nadeau & Bengio, 2003); Holm-adjusted p-values cover four comparisons. This correction is approximate, not an external validation interval.

Four theory-guided moderation parameters are jointly evaluated: status × income, agency × income, status × weighted purchasing experience, and agency × weighted purchasing experience. Income is the ordered category score, not income measured in dollars; purchasing experience is the corrected weighted score. Both moderators are centered and standardized. Because latent interactions are not ordinary linear WLSMV path terms and error-prone point factor scores can distort moderation (Pieters et al., 2022), a separate two-stage ordinal-probit analysis is performed. First, the six-indicator conditional WLSMV measurement model is fitted with all 14 covariates predicting both factors but without haggling as an indicator or outcome. Second, a cumulative-probit likelihood is maximized for haggling conditional on the items and covariates, integrating over each respondent’s WLSMV-based posterior factor distribution. The outcome response error variance is fixed to one; all 14 direct covariates, both latent factors, and the four products are entered together. This is a two-stage conditional likelihood estimator, not a claim that WLSMV directly estimates latent products.

Paired-case resampling (250 attempts, seed 241228) re-estimates the WLSMV measurement point estimates and conditional likelihood in each resample. Percentile confidence intervals and bootstrap covariance-based Wald tests account for both stages; individual p-values are Benjamini–Hochberg adjusted across the four interactions. The omnibus four-term Wald test and two moderator-specific block tests are reported; block-wise Holm-adjusted results accompany nominal p-values. The same specification is fitted without interactions for descriptive comparison. Quadrature sensitivity is examined at 16, 20, 28 and 36 nodes per dimension; the primary moderation fit uses 28 nodes, and bootstrap fits use 20.

Finally, frequent haggling is defined as response 4 or 5 (somewhat often or definitely often). In the full-sample additive WLSMV model, status and agency are fixed at −1, 0 and +1 in residual latent-standard-deviation units, with zero the reference level rather than necessarily the empirical marginal factor mean. Other observed predictors retain their empirical joint distribution. Predicted probabilities use the model’s ordinal thresholds and conditional residual variance; robust delta-method intervals use the full WLSMV parameter covariance including the derived residual variance. Comparisons are sample-standardized conditional scenarios, not interventions or estimates of population incidence. Coupon, income and purchasing-experience contrasts hold both factors at their reference levels, change the designated covariate and average over the remaining observed predictors. Additional item-response profiles integrate over their posterior latent-factor distributions and are reported descriptively.

## 4. Results: exploratory measurement screening

Polychoric correlations were estimated under a latent bivariate normal threshold model. The nine-item polychoric matrix is positive definite (minimum eigenvalue = .277); overall KMO = .655. Permutation parallel analysis (250 independently permuted datasets, 95th-percentile eigenvalues) supports three dimensions: observed eigenvalues 2.451, 2.263, 1.294 exceed null thresholds 1.446, 1.298, 1.194. This is a principal-component eigenvalue version of ordinal parallel analysis (Timmerman & Lorenzo-Seva, 2011), not their preferred minimum-rank factor extraction implementation. Oblique exploratory minimum-residual factor analysis and simple-structure models were estimated from the polychoric matrix. Table 3 reports the exploratory loadings and retained-item estimates; Table 4 compares the internal consistency and model-based reliability of the candidate dimensions.

**Table 3**

*Initial exploratory factor patterns and ULS correlation-moment loadings*

| Indicator | EFA F1 | F2 | F3 | 3-factor $\lambda$ | Retained $\lambda$ [95% CI] |
| --- | --- | --- | --- | --- | --- |
| Status importance | 0.80 | -0.01 | 0.16 | 0.71 | 0.75 [0.65, 0.85] |
| Showing off wealth | 0.87 | -0.02 | -0.03 | 0.89 | 0.88 [0.79, 0.96] |
| Trendiness | 0.69 | 0.01 | -0.12 | 0.75 | 0.72 [0.63, 0.80] |
| Decision confidence | -0.04 | 0.80 | -0.09 | 0.73 | 0.81 [0.67, 0.95] |
| Money-wise self-perception | 0.00 | 0.76 | 0.15 | 0.82 | 0.68 [0.57, 0.80] |
| Optimism | 0.07 | 0.54 | -0.10 | 0.52 | 0.60 [0.46, 0.73] |
| Saving importance | -0.02 | 0.31 | 0.52 | 0.76 | Not retained |
| Coupon importance | 0.08 | -0.11 | 0.67 | 0.45 | Not retained |
| Price importance | -0.08 | -0.03 | 0.50 | 0.44 | Not retained |

*Note.* F1 = status; F2 = agency; F3 = economic attitudes. $\lambda$ = standardized loading. CIs are percentile respondent bootstrap intervals (500 replications) from the retained six-item model.

**Table 4**

*Initial internal consistency and ULS model-based reliability*

| Candidate factor | Raw $\alpha$ | Ordinal $\alpha$ | $\omega$ (3-factor) | AVE | $\omega$ (2-factor) |
| --- | --- | --- | --- | --- | --- |
| Status orientation | 0.762 | 0.824 | 0.828 | 0.618 | 0.828 |
| Decision agency | 0.680 | 0.733 | 0.740 | 0.495 | 0.741 |
| Value orientation | 0.422 | 0.579 | 0.573 | 0.324 | — |

*Note.* $\omega$ is model-implied composite reliability on the latent-response scale; AVE is the average squared standardized loading. No reliability estimate is possible for the single-item outcome.

Taken together, Tables 3 and 4 support retaining two psychological dimensions despite evidence of three broad item groupings. Table 3 shows that the status indicators load primarily on F1 (.69–.87) and the agency indicators on F2 (.54–.80), whereas the economic items form a less coherent third grouping. Table 4 documents the corresponding differences in reliability and average variance extracted. The economic items have poor internal consistency (raw $\alpha = .422$; ULS ordinal $\omega = .573$), low AVE (.324), and a saving-item cross-loading on agency (.312). The status and agency measures have stronger provisional coherence (ULS $\omega = .828$ and .741). The polychoric HTMT ratio between them is .170. This exploratory screening guides, but does not independently confirm, the following ordinal measurement model. The economic indicators are consequently retained as separately observed predictors rather than dropped from the theoretical comparison.

## 5. Results: WLSMV measurement replication and structural modelling

The formal WLSMV analysis reproduces the earlier correlation-moment pattern using a dedicated ordinal SEM estimator. Table 5 presents global fit for the matched-indicator alternatives and principal structural models. Scaled and robust indices are clearly separated because their computations differ. Fit indices for the primary covariate-adjusted model are conditional on observed X.

**Table 5**
*WLSMV global model fit: measurement and structural models*

| Model | Scaled $\chi^2$ (df) | p | Scaled CFI / TLI | Scaled RMSEA [90% CI] | Robust CFI / TLI | Robust RMSEA [90% CI] | SRMR |
| --- | --- | --- | --- | --- | --- | --- | --- |
| One factor, 6 items | 323.21 (9) | < .001 | .627<br>.378 | .322<br>[.292, .352] | .520<br>.200 | .313<br>[.278, .350] | .190 |
| Two factors, 6 items | 13.41 (8) | .098 | .994<br>.988 | .045<br>[.000, .085] | .992<br>.986 | .042<br>[.000, .093] | .038 |
| Two factors, equal loadings | 32.35 (12) | .001 | .976<br>.970 | .071<br>[.042, .101] | .947<br>.934 | .090<br>[.057, .124] | .049 |
| One factor, 9 items | 461.27 (27) | < .001 | .552<br>.403 | .218<br>[.201, .236] | .389<br>.186 | .239<br>[.215, .263] | .185 |
| Three factors, 9 items | 82.38 (24) | < .001 | .940<br>.910 | .085<br>[.065, .105] | .866<br>.799 | .119<br>[.090, .149] | .081 |
| Two-factor SEM, unadjusted | 17.21 (12) | .142 | .994<br>.990 | .036<br>[.000, .071] | .994<br>.989 | .031<br>[.000, .077] | .035 |
| Three-factor SEM, unadjusted | 93.87 (30) | < .001 | .936<br>.904 | .079<br>[.062, .098] | .859<br>.789 | .111<br>[.086, .138] | .077 |
| Two-factor SEM, adjusted | 90.25 (68) | .037 | .977<br>.993 | .031<br>[.008, .047] | — | — | .025 |

*Note.* $N = 338$ throughout. $\chi^2$ is mean- and variance-adjusted (scaled and shifted). Robust CFI/TLI and RMSEA are distinct categorical-corrected indices from the scaled versions; conditional-X models in this lavaan version do not return the distinct robust alternatives (—). SRMR is the standardized root mean square residual. Models on six and nine indicators have different observed moments; no formal difference test is inferred across those item sets.

In the six-item comparison reported in Table 5, the two-factor model exhibits substantially better fit than the single-factor model (scaled $\chi^2(8) = 13.41$, $p = .098$, scaled CFI = .994, TLI = .988, RMSEA = .045, SRMR = .038; robust CFI = .992, robust RMSEA = .042). The corresponding one-factor model fits poorly (robust CFI = .520; robust RMSEA = .313). Constraining the loadings to equality within each factor significantly worsens fit (robust $\Delta\chi^2(4) = 20.28$, $p < .001$). This indicates that an equal-weight mean score is a simplification, supporting the use of latent factors for explanatory analysis while retaining composite-score models as a transparent sensitivity and prediction approach.

For the nine-item candidate set in Table 5, the three-factor model improves on a single common factor but fits substantially less well than would be desired (scaled $\chi^2(24) = 82.38$, $p < .001$; robust CFI = .866, robust RMSEA = .119; SRMR = .081). Its economic-attitude loadings are uneven (.820 for saving, .419 for coupons, .459 for price), and the model-implied $\omega = .598$ and AVE = .353 reinforce the initial measurement concern. These results justify modelling economic attitudes separately; they do not show that economic attitudes are unrelated to bargaining. Table 6 reports the standardized loadings for the retained two-factor measurement specification.

**Table 6**
*Standardized WLSMV loadings for the retained two-factor measurement model*

| Factor | Indicator | $\lambda$ | Robust SE | 95% CI | p | $\theta$ |
| --- | --- | --- | --- | --- | --- | --- |
| Status | Status importance | .745 | .036 | [.674, .815] | < .001 | .445 |
| Status | Showing off wealth | .887 | .031 | [.826, .948] | < .001 | .213 |
| Status | Trendiness | .717 | .035 | [.649, .785] | < .001 | .485 |
| Agency | Decision confidence | .826 | .055 | [.718, .935] | < .001 | .317 |
| Agency | Money-wise self-perception | .684 | .053 | [.580, .788] | < .001 | .532 |
| Agency | Optimism | .583 | .051 | [.484, .683] | < .001 | .660 |

*Note.* $\lambda$ = standardized factor loading (std.all); SE and confidence intervals are robust delta-method estimates; $\theta = 1 - \lambda^2$, standardized uniqueness. Each indicator is ordinal with free thresholds; cross-loadings and residual covariances are constrained to zero. Factor variances are fixed to one.

As reported in Table 6, the standardized status loadings range from .717 to .887, with $\omega = .828$ and AVE = .619. For perceived decision agency, loadings range from .583 to .826, with $\omega = .744$ and AVE = .497. This is acceptable provisional coherence for status and borderline convergent validity for agency, not proof of content validity. The WLSMV latent correlation is .155 (95% CI [.018, .291], $p = .026$); the low magnitude, alongside the large fit deterioration under a single factor, supports treating the factors as distinguishable. All measurement models converged and the software’s post-estimation admissibility checks passed. Figure 2 presents the retained CFA.

**Figure 2**
*Retained ordinal two-factor measurement model (WLSMV)*

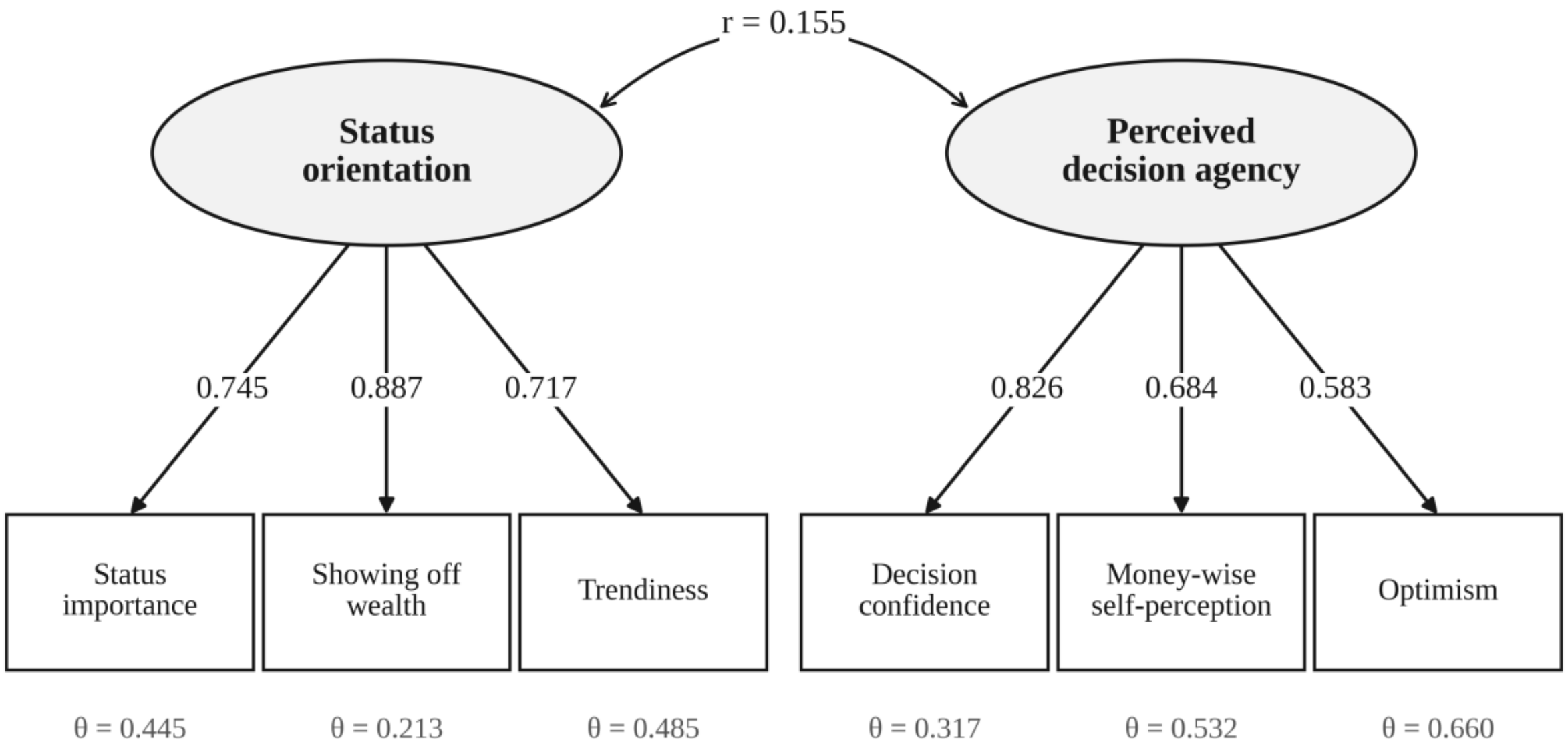

*Note.* Standardized loadings and residual variances ($\theta$) are shown. Ellipses indicate latent variables, rectangles observed ordered indicators, and the double-headed arrow their latent correlation. All six loadings are significant at $p < .001$; $N = 338$. This is the unadjusted measurement model, not the covariate-adjusted structural specification.

## 5.1 Unadjusted and covariate-adjusted latent structural models

With haggling represented by its underlying ordinal response, the unadjusted two-factor WLSMV structural model yields $\beta = .247$ for status (95% CI [.135, .359], $p < .001$) and $\beta = .164$ for agency (95% CI [.044, .284], $p = .007$). The latent-response $R^2 = .100$, closely matching the initial unweighted correlation-moment estimates in Table A2. As reported in Table 5, scaled $\chi^2(12) = 17.21$, $p = .142$, robust CFI = .994, robust RMSEA = .031, and SRMR = .035. Under the inferior three-factor alternative, status is positive ($\beta = .278$, $p < .001$), while agency ($\beta = .123$, $p = .138$) and the economic factor ($\beta = .094$, $p = .338$) have intervals including zero. The measurement results, rather than the statistical significance of a structural coefficient, guide the decision to represent economic attitudes separately.

The primary adjusted SEM regresses haggling and both latent factors on the 14 observed economic and control predictors. It converged with admissible parameter estimates and a full-rank asymptotic moment covariance matrix (147/147; minimum eigenvalue = .0645). The global fit indices in Table 5 indicate that scaled $\chi^2(68) = 90.25$, $p = .037$, rejects strict exact fit, while scaled CFI = .977, TLI = .993, RMSEA = .031 (90% CI [.008, .047]) and SRMR = .025 suggest relatively small approximate misfit. Maximum absolute residual conditional response correlation is .075. The distinct categorical-corrected robust CFI/TLI/RMSEA are unavailable under this conditional-X specification, so only the scaled indices are reported. Thus, the adjusted model shows qualified approximate fit rather than exact fit. Table 7 presents the direct paths from both latent factors and the 14 observed economic and control predictors to the ordinal haggling response.

**Table 7**

*Full covariate-adjusted ordinal structural model: direct haggling paths*

| Predictor | B | Robust SE | $\beta$ | $\beta$ 95% CI | p | q |
| --- | ---: | ---: | ---: | ---: | ---: | ---: |
| Status orientation | .243 | .054 | .243 | [.135, .350] | < .001 | < .001 |
| Decision agency | .189 | .059 | .199 | [.075, .323] | .001 | .011 |
| Saving importance | .009 | .058 | .009 | [−.100, .118] | .871 | .871 |
| Coupon importance | .166 | .058 | .158 | [.052, .264] | .004 | .023 |
| Price importance | −.064 | .069 | −.061 | [−.189, .068] | .359 | .718 |
| Age group | .022 | .063 | .021 | [−.096, .137] | .727 | .845 |
| Education | −.030 | .062 | −.028 | [−.143, .087] | .632 | .845 |
| Income | −.198 | .073 | −.188 | [−.321, −.054] | .007 | .027 |
| Employment security | −.042 | .063 | −.040 | [−.158, .078] | .505 | .808 |
| Weighted experience | .139 | .063 | .132 | [.017, .247] | .028 | .089 |
| New England | .236 | .313 | .042 | [−.066, .149] | .451 | .801 |
| South Atlantic | .061 | .196 | .024 | [−.127, .174] | .757 | .845 |
| East South Central | .308 | .198 | .105 | [−.027, .236] | .121 | .321 |
| West South Central | −.051 | .192 | −.018 | [−.155, .118] | .792 | .845 |
| Mountain | −.356 | .258 | −.100 | [−.241, .040] | .167 | .382 |
| Pacific | .065 | .208 | .021 | [−.111, .153] | .754 | .845 |

*Note.* N = 338. B is an unstandardized probit latent-response coefficient; $\beta$ is std.all with robust delta-method CI. The p-value tests B = 0 using robust SE; q is Benjamini–Hochberg adjusted across all 16 displayed direct haggling slopes. Middle Atlantic is the region reference; B for region indicates the contrast with that category. Factor regressions on all 14 exogenous covariates, residual covariance, ordinal thresholds and complete SEs are in the reproducibility archive. Coefficients are not odds ratios.

Table 7 shows positive adjusted latent structural paths for status orientation ($\beta = .243$, 95% CI [.135, .350], $p < .001$, $q < .001$), perceived agency ($\beta = .199$, 95% CI [.075, .323], $p = .001$, $q = .011$), and coupon importance ($\beta = .158$, 95% CI [.052, .264], $p = .004$, $q = .023$). Saving and price importance do not show clear independent relationships ($p = .871$ and .359, respectively). Income has a negative direct association ($\beta = -.188$, $p = .007$, $q = .027$), but weighted experience is nominally positive and does not survive the 16-slope correction ($\beta = .132$, $p = .028$, $q = .089$). The haggling latent-response $R^2$ is .196; $R^2$ for status and agency is .096 and .188 respectively. The direct associations are conditional on the other latent factor and observed covariates; they are neither mediated causal effects nor evidence that haggling actually produced status or financial benefits.

**Figure 3**
*Covariate-adjusted WLSMV structural model: focal direct paths*

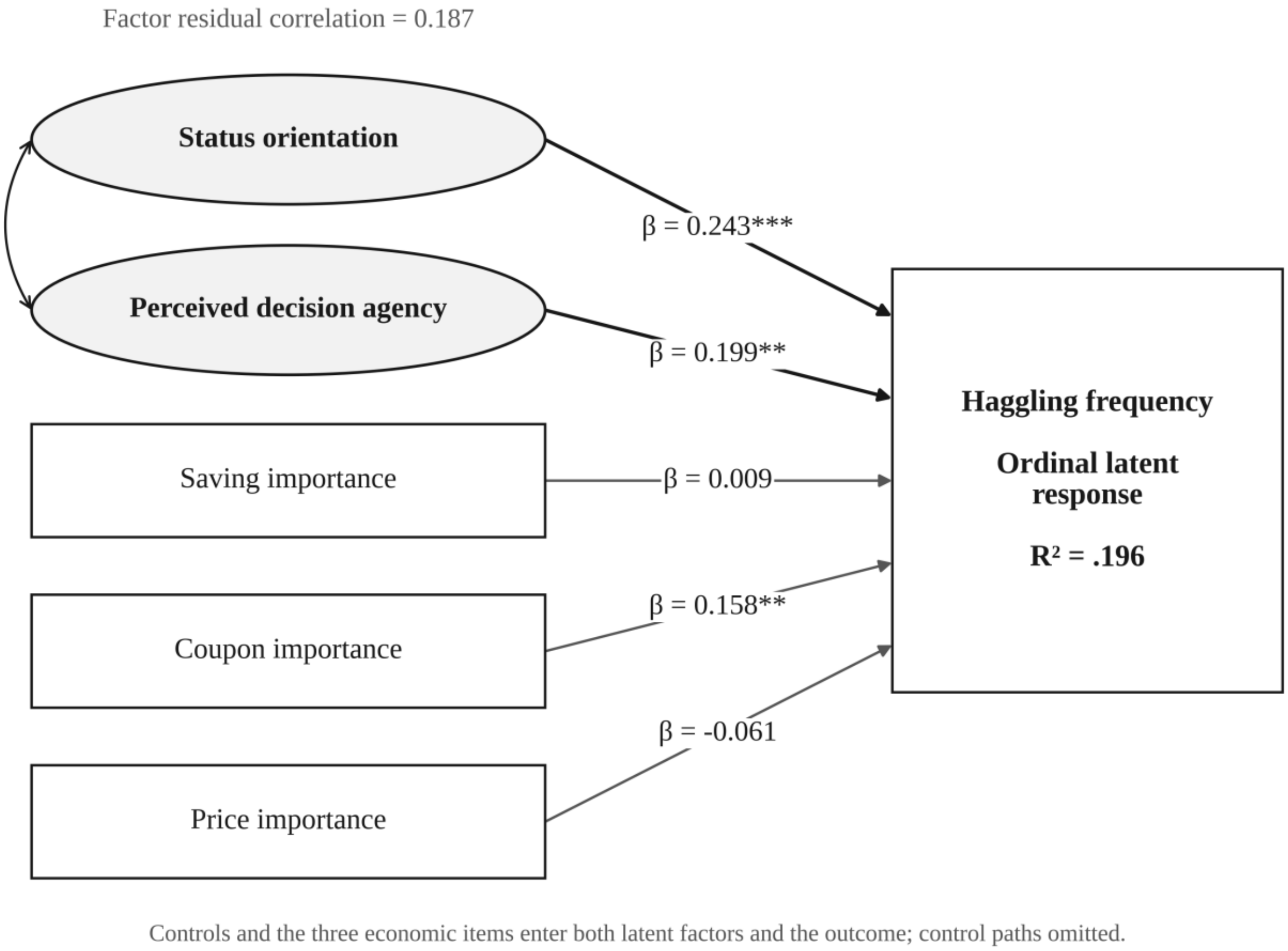

*Note.* Standardized $\beta$; *** $p < .001$, ** $p < .01$, based on robust unstandardized slope tests. Both latent factors are regressed on the same 14 exogenous covariates as the haggling response; other control and measurement paths are omitted for readability. Double-headed arrow denotes factor residual correlation (.187). Outcome $R^2$ refers to the continuous latent response underlying the ordered rating; $N = 338$. Arrows represent statistical specification, not demonstrated causal effects.

## 5.2 Robust WLSMV incremental tests

Table 8 compares four sets of direct-path restrictions against the full adjusted model, testing whether each block contributes explanatory information beyond the remaining predictors.

**Table 8**
*Robust direct-path restrictions in the adjusted WLSMV model*

| Restricted block | df | Wald $\chi^2$ | p | q | Scaled $\Delta\chi^2$ | p | q | $\Delta R^2$ |
| --- | --- | --- | --- | --- | --- | --- | --- | --- |
| Status orientation | 1 | 19.86 | $< .001$ | $< .001$ | 19.24 | $< .001$ | $< .001$ | .022 |
| Decision agency | 1 | 10.21 | .001 | .002 | 9.91 | .002 | .002 | .018 |
| Economic attitudes | 3 | 8.92 | .030 | .030 | 8.67 | .034 | .034 | .018 |
| Status + agency | 2 | 39.31 | $< .001$ | $< .001$ | 38.52 | $< .001$ | $< .001$ | .099 |

*Note.* All tests compare the same full adjusted specification and same fixed covariates; factor–covariate regressions remain free. Wald tests use robust covariance. Scaled $\Delta\chi^2$ is the Satorra (2000) scaled-and-shifted nested difference, not a subtraction of scaled global $\chi^2$. q-values adjust each test family across four block restrictions. $\Delta R^2$ is the descriptive change in lavaan latent-response $R^2$ when the respective paths are fixed at zero and remaining parameters are reestimated; these increments need not sum.

As shown in Table 8, the status and agency direct blocks each improve fit beyond the other predictors (robust Wald $\chi^2(1) = 19.86$ and 10.21, respectively; $q < .001$ and $q = .002$). Jointly constraining both psychological paths to zero produces a robust scaled difference $\chi^2(2) = 38.52$, $p < .001$, and a corresponding $R^2$ difference of .099 (full .196 versus .097 under the joint restriction). The three separate economic paths also jointly contribute in the latent model (robust Wald $\chi^2(3) = 8.92$, $p = .030$, $q = .030$; scaled $\Delta\chi^2(3) = 8.67$, $p = .034$, $q = .034$). This evidence contrasts with the weaker unique economics block in the composite-score models below. We therefore characterize the role of economic attitudes as specification-dependent, not absent: coupon importance accounts for the clearest individual economic association. The joint psychological result is the most consistently replicated incremental finding within these data.

# 6. Complementary adjusted ordinal regression and robust block tests

The earlier complementary proportional-odds model uses observed equal-weighted means of the retained three-indicator status and agency scales, standardized before fitting. This cumulative logit likelihood model provides readily interpretable odds ratios and retains all 338 respondents but does not propagate latent measurement uncertainty (McCullagh, 1980). Robust sandwich covariance uses a finite-sample adjustment. A stacked four-binary-logit robust comparison found no clear evidence of proportional-odds violation globally, $\chi^2(48) = 53.06$, $p = .285$; the focal tests range from $p = .084$ to .989. This does not prove proportionality, particularly for the 28 top-category observations. All ten likelihood fits converged. Table 9 reports selected coefficients and adjusted odds ratios from the full composite-score model, which provides a complementary assessment of the latent-model results.

**Table 9**
*Selected coefficients from the full proportional-odds model*

| Predictor | B | SE | OR | 95% CI | p | q |
|---|---:|---:|---:|---:|---:|---:|
| Saving importance | 0.039 | 0.109 | 1.04 | [0.84, 1.29] | .725 | .892 |
| Coupon importance | 0.300 | 0.124 | 1.35 | [1.06, 1.72] | .016 | .0502 |
| Price importance | -0.138 | 0.101 | 0.87 | [0.71, 1.06] | .173 | .359 |
| Decision agency | 0.324 | 0.120 | 1.38 | [1.09, 1.75] | .007 | .0502 |
| Status orientation | 0.399 | 0.117 | 1.49 | [1.19, 1.87] | $< .001$ | .010 |
| Income | -0.318 | 0.127 | 0.73 | [0.57, 0.93] | .013 | .0502 |
| Weighted experience | 0.274 | 0.112 | 1.32 | [1.06, 1.64] | .015 | .0502 |

*Note.* $N = 338$; odds ratio (OR) per 1 SD increase. Controls include region dummies; full output is supplied in the archive. Full-model McFadden pseudo-$R^2 = .054$; AIC = 1024.70; BIC = 1101.16. The q-values are Benjamini–Hochberg-adjusted p-values across all 16 slopes (Benjamini & Hochberg, 1995). A q below .05 is evidence under the stated false-discovery-rate procedure, not the probability that an individual finding is false.

In the complementary ordinal logit reported in Table 9, status again has the strongest focal association (OR = 1.49, $p < .001$, $q = .010$). Conditional on the other predictors, a one-standard-deviation increase in the status composite corresponds to 49% higher cumulative odds of being in a higher haggling category, under the proportional-odds assumption. Decision agency (OR = 1.38) and coupon importance (OR = 1.35) are nominally significant, with individual q-values of .05016 when adjusting all 16 slopes. These q-values are narrowly above .05, whereas the corresponding adjusted WLSMV associations remain evident under its separate 16-slope adjustment. Income and purchase history also warrant caution. This contrast is consistent with differences in link function, latent measurement error treatment and conditioning; it is not independent confirmation from a new sample. Saving and price importance intervals include one. Table 10 then compares the incremental contribution of economic attitudes, agency, and status in the scored-outcome and composite ordinal models.

**Table 10**
*Robust added-block comparisons: scored outcome and ordinal outcome*

| Added block \| base | F df | F | p | q | Ordinal $\chi^2$ | p | q | $\Delta R^2$ |
|---|---:|---:|---:|---:|---:|---:|---:|---:|
| Economic \| C | 3, 323 | 2.48 | .061 | .072 | 8.56 | .036 | .045 | 0.023 |
| Agency \| C + E | 1, 322 | 8.60 | .004 | .009 | 9.00 | .003 | .007 | 0.026 |
| Status \| C + E + A | 1, 321 | 11.57 | $< .001$ | .004 | 11.65 | $< .001$ | .003 | 0.036 |
| Economic \| C + A + S | 3, 321 | 2.35 | .072 | .072 | 7.36 | .061 | .061 | 0.021 |
| Agency \| C + E + S | 1, 321 | 6.39 | .012 | .020 | 7.24 | .007 | .012 | 0.018 |

*Note.* C = controls; E = economic attitudes; A = agency; S = status. HC3 Wald F uses scored outcome 1–5 (MacKinnon & White, 1985). Ordinal tests are sandwich Wald $\chi^2$ with 3 df for E and 1 df for A or S. BH separately over five distinct tests in each method. Status in the full model is also its unique test. $\Delta R^2$ refers to OLS only.

Table 10 shows that the three-item economic block is significant when entered before status and agency in the composite ordinal regression (Wald $\chi^2(3) = 8.56$, $p = .036$, $q = .045$), but not in the corresponding scored-outcome HC3 test ($p = .061$). The economic block is not uniquely significant in the full composite model (ordinal $p = .061$; HC3 $p = .072$). By contrast, the primary adjusted latent WLSMV model (Table 8) finds a unique economic block association. Agency and status retain unique block evidence under all three approaches, which is the more robust conclusion. Full scored-outcome OLS $R^2 = .146$ (adjusted .103); status adds .036 and agency uniquely .018. The OLS $R^2$, cumulative-logit pseudo-$R^2$, and WLSMV latent-response $R^2$ quantify different outcomes/scales and should not be equated.

## 7. Nested cross-validation of composite-score models

Three repetitions of stratified five-fold outer cross-validation (15 outer folds) were used; each outer training set contained a stratified three-fold inner loop. Ten fixed candidate specifications were compared. Each non-intercept candidate was tuned over ridge penalties $\lambda = 0.1, 1, 10$ in the inner training data; standardization, fitting and penalty selection did not use outer test outcomes. The same outer folds assessed all candidates and the procedure that chose both the specification and penalty using inner ranked probability score (RPS). The intercept-only benchmark predicts training-set category frequencies. Nested validation reduces selection-induced optimism (Varma & Simon, 2006), but item-set discovery preceded cross-validation on these same respondents; hence this is not a wholly untouched evaluation of construct discovery. The cross-validation results concern regularized composite-score ordinal regressions, not the newly fitted latent WLSMV estimator; the distinct WLSMV prediction analysis is reported next. Table 11 reports held-out ordinal prediction metrics for each candidate and for the nested selection procedure, distinguishing model comparison from the performance of the selection procedure itself.

**Table 11**
*Held-out prediction performance across 15 outer folds*

| Specification | RPS | Log loss | MAE | Accuracy | ΔRPS | 95% conditional CI |
| --- | ---: | ---: | ---: | ---: | ---: | ---: |
| Intercept | 0.1824 | 1.5398 | 1.153 | 27.2% | 0.0000 | [0.0000, 0.0000] |
| Controls | 0.1815 | 1.5365 | 1.122 | 28.0% | -0.0009 | [-0.0066, 0.0049] |
| Status only | 0.1770 | 1.5169 | 1.107 | 28.9% | -0.0054 | [-0.0114, 0.0000] |
| Agency only | 0.1799 | 1.5290 | 1.129 | 32.6% | -0.0025 | [-0.0063, 0.0012] |
| Status + agency | 0.1750 | 1.5082 | 1.091 | 33.7% | -0.0074 | [-0.0143, -0.0006] |
| Status + agency + value | 0.1735 | 1.5017 | 1.079 | 30.9% | -0.0089 | [-0.0158, -0.0020] |
| Controls + value | 0.1801 | 1.5306 | 1.111 | 27.8% | -0.0023 | [-0.0085, 0.0040] |
| Controls + value + agency | 0.1768 | 1.5162 | 1.087 | 29.4% | -0.0056 | [-0.0128, 0.0016] |
| Controls + status + agency | 0.1728 | 1.4986 | 1.068 | 33.2% | -0.0096 | [-0.0178, -0.0011] |
| Full | 0.1716 | 1.4930 | 1.058 | 31.5% | -0.0108 | [-0.0191, -0.0026] |
| Nested selected | 0.1754 | 1.5106 | 1.083 | 31.4% | -0.0070 | [-0.0139, 0.0001] |

*Note.* Lower RPS, log loss and MAE are better; higher accuracy is better. RPS = mean squared discrepancy between predicted and observed cumulative probabilities across four cutpoints (Epstein, 1969), normalized to [0,1]. MAE uses expected rating; accuracy uses modal category. ΔRPS = candidate − intercept. Intervals are 2,000 paired respondent-bootstrap intervals over already-fitted out-of-fold predictions, conditional on these folds; they do not capture full repeated-training and specification-discovery uncertainty.

Table 11 shows that the full candidate has the lowest mean held-out RPS (.1716 vs .1824 for intercept and .1815 for controls), a 5.9% improvement over intercept and 5.5% over controls. The controls-plus-status-and-agency candidate is close (.1728). The nested selected procedure (which is the more honest estimate of model/penalty selection) yields RPS .1754, a 3.9% improvement over intercept; conditional ΔRPS CI [−.0139, .0001] includes zero. Its modal-category accuracy is 31.4%, compared with 27.2% for intercept; the status-plus-agency candidate has higher accuracy (33.7%) but worse probability scoring than the full model. No optimizer failures occurred. The full candidate’s performance is descriptive; it was singled out after comparing all candidates.

The inner procedure selected full in four of 15 outer folds, status + agency + value in six, status + agency in three, and controls + status + agency in two. The variation in selected specifications, modest absolute gain and uncertain selected-procedure improvement argue against deployment as a consumer-level prediction system. The practical contribution concerns heterogeneity of negotiation orientation and generates new field-testable propositions.

## 8. Cross-validation of the fixed latent WLSMV specifications

All 30 WLSMV training fits (15 adjusted and 15 unadjusted) converged and passed the admissibility checks. Across the adjusted WLSMV folds, the maximum absolute difference between 32- and 48-node category probabilities was .000021, and category probabilities summed to one within numerical tolerance. Table 12 compares the three-repeat held-out metrics; Table 13 reports approximate corrected paired comparisons.

**Table 12**
*Repeated stratified five-fold validation of latent WLSMV predictions*

| Model | RPS | Log loss | MAE | Accuracy | Brier: frequent |
| --- | ---: | ---: | ---: | ---: | ---: |
| Intercept only | 0.1824 | 1.5396 | 1.153 | 27.2% | 0.2071 |
| Covariates-only probit (ML) | 0.1833 | 1.5486 | 1.119 | 26.2% | 0.2081 |
| Unadjusted latent WLSMV | 0.1764 | 1.5171 | 1.096 | 32.6% | 0.1973 |
| Adjusted WLSMV, no indicators | 0.1833 | 1.5486 | 1.119 | 26.2% | 0.2081 |
| Adjusted latent WLSMV | 0.1775 | 1.5292 | 1.080 | 31.1% | 0.1990 |

*Note.* $N = 338$; each respondent is evaluated once per repeat (three repeats; 1,014 held-out predictions per model). RPS = normalized ranked probability score; MAE = mean absolute difference between response category and its predicted expectation; accuracy = percentage correctly classified by modal category. Brier score is for categories 4–5. Lower RPS, log loss, MAE and Brier are preferable; higher accuracy is preferable. All predictions are evaluated on held-out cases.

**Table 13**
*Paired held-out RPS comparisons: adjusted latent WLSMV versus benchmarks*

| Comparator | ΔRPS | Corrected 95% CI | p | Holm p | RPS skill |
| --- | ---: | ---: | ---: | ---: | ---: |
| Intercept only | −.0048 | [−.0193, .0098] | .494 | .988 | 2.7% |
| Covariates-only probit (ML) | −.0056 | [−.0149, .0036] | .213 | .852 | 3.1% |
| Unadjusted latent WLSMV | .0012 | [−.0088, .0111] | .806 | .988 | -0.7% |
| Adjusted WLSMV, no indicators | −.0056 | [−.0149, .0036] | .213 | .852 | 3.1% |

*Note.* ΔRPS = adjusted model minus comparator; negative favors adjusted WLSMV. Skill = 1 − mean RPS(adjusted)/mean RPS(comparator). Corrected t intervals and nominal tests use 15 paired fold differences and an approximate variance inflation for repeated five-fold validation. Holm adjustment covers the four listed comparisons (including the nearly redundant covariate-only benchmarks).

As shown by the held-out scoring metrics in Table 12, the adjusted latent model achieves RPS = .1775, compared with .1824 for the intercept-only model (2.7% relative improvement), .1833 for the covariates-only maximum-likelihood probit (3.1% improvement), and .1764 for the unadjusted latent WLSMV model. The adjusted model has the lowest absolute error of the expected category, but the unadjusted latent model has slightly better RPS, log loss, Brier score and modal accuracy. The paired comparisons in Table 13 show that no corrected confidence interval for the adjusted model’s RPS difference excludes zero; none of the comparisons is statistically significant. For example, the adjusted model’s RPS advantage over the intercept-only benchmark is −.0048 (corrected 95% CI [−.0193, .0098], $p = .494$). Thus, adjustment serves the primary explanatory research question, whereas the simpler psychological model is descriptively more competitive for ordered-probability prediction. Neither result establishes an externally validated prediction system.

For frequent haggling, the adjusted model’s mean predicted probability is 29.4%, compared with the observed prevalence of 29.3% (99 of 338). Its held-out probability discrimination is modest (AUC = .628, based on averaging the three test predictions for each respondent). Figure 4 groups those averaged predictions into quintiles: observed frequent haggling increases from 14.7% in the lowest predicted quintile to 41.2% in the highest. However, the lowest quintile is underpredicted (10.5% versus 14.7%), and the highest quintile overpredicted (50.4% versus 41.2%). Overall prevalence agreement therefore does not imply well-calibrated individual probabilities.

**Figure 4**
*Calibration of frequent haggling probabilities from held-out WLSMV predictions*

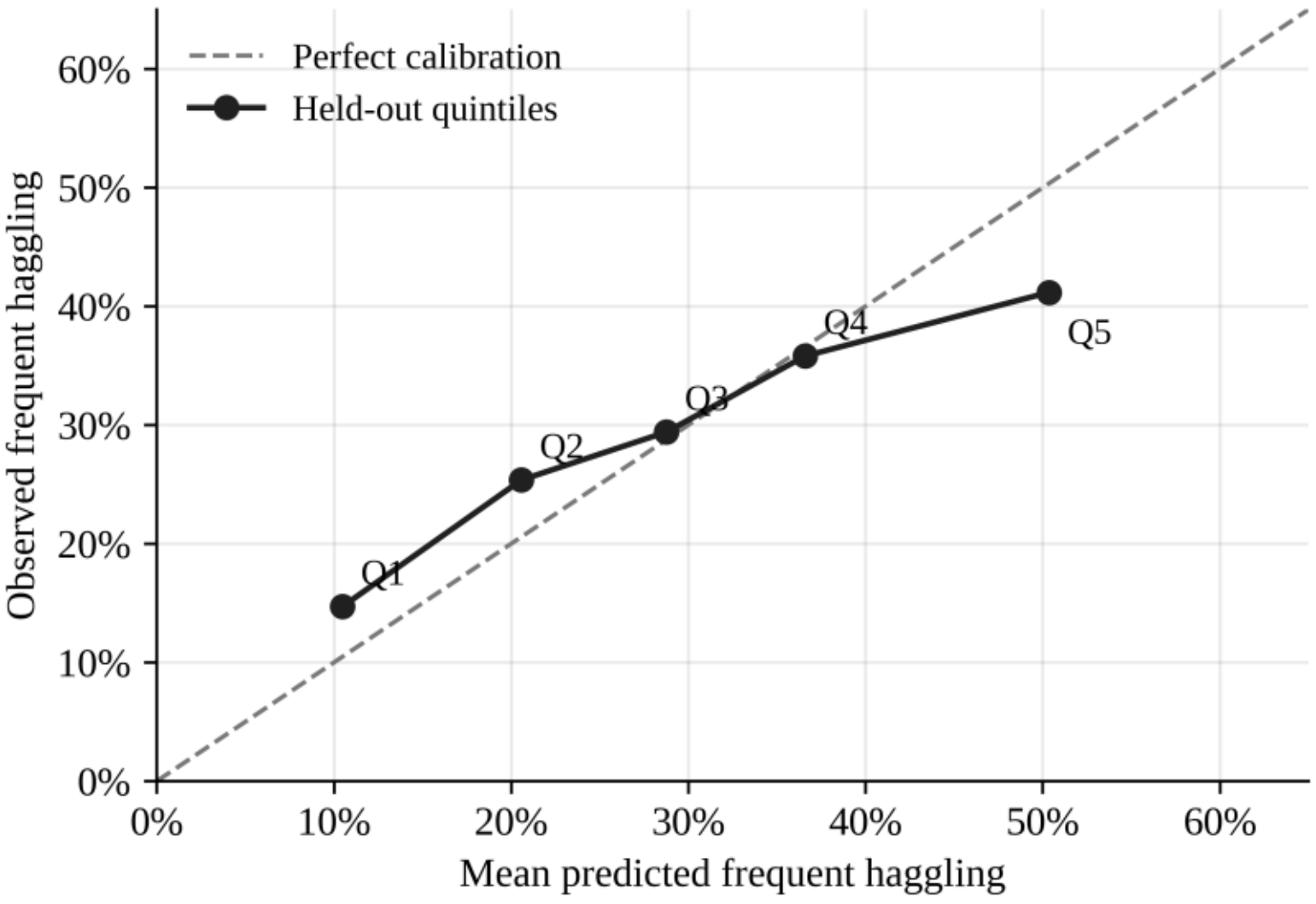

*Note.* Quintiles Q1–Q5 group each respondent by their mean of three independently held-out fold predictions; each group contains 67 or 68 respondents. The observed proportions are descriptive; the dashed diagonal denotes perfect calibration.

## 9. Sensitivity analyses and interpretation

Table 14 compares the focal standardized direct paths in the primary WLSMV model with six alternative specifications, assessing sensitivity to sample composition, measurement choices and covariate coding.

**Table 14**

*Sensitivity of adjusted WLSMV standardized direct-path estimates*

| Specification | N | Status $\beta$ [95% CI] | Agency $\beta$ [95% CI] | Coupon $\beta$ [95% CI] |
| --- | --- | --- | --- | --- |
| Primary adjusted | 338 | .243 [.135, .350] | .199 [.075, .323] | .158 [.052, .264] |
| Identifier agreement | 314 | .247 [.135, .359] | .220 [.091, .348] | .179 [.061, .297] |
| Female/male + gender | 337 | .236 [.130, .342] | .188 [.063, .313] | .170 [.062, .277] |
| Purchase breadth | 338 | .255 [.148, .361] | .199 [.074, .324] | .154 [.050, .258] |
| Categorical demographics | 338 | .261 [.154, .367] | .201 [.079, .322] | .159 [.049, .269] |
| Risk willingness and speed | 338 | .232 [.121, .344] | .179 [.046, .312] | .163 [.057, .270] |
| Four-item status | 338 | .210 [.106, .314] | .202 [.077, .326] | .161 [.056, .266] |

*Note.* Robust standardized estimates and pointwise 95% CIs. The primary model and all six variants converged and passed lavaan’s admissibility check. Alternative demographic indicators increase the moment covariance dimension to 210; its numerical rank is 207, so treat that fit as a sensitivity check with additional caution. Four-item status includes wearing brand names; the breadth variant replaces weighted history with category count.

Across the six WLSMV variants in Table 14, the status path remains positive ($\beta$ approximately .210–.261), agency remains positive (.179–.220), and coupon importance remains positive (.154–.179); pointwise 95% intervals exclude zero in every variant. The result is not attributable solely to the specific status-item choice, the investigator-defined experience weights, the inclusion of cases without strict identifier agreement, or the numerical coding of demographics. However, the categorical-demographic model has a rank-deficient asymptotic moment covariance matrix, and sensitivity analyses are not multiplicity-adjusted replications. The earlier composite-score sensitivity results are retained in Table A3 as further within-sample triangulation. Convergence and admissibility are necessary but not sufficient for good model specification.

### 9.1 Discriminant validity: decision agency, risk willingness, and decision speed

Risk willingness and decision speed are single ordinal items and cannot be validated as multi-indicator latent factors. The former asks about willingness to take risks in purchases, investments and life choices, with higher codes indicating greater willingness rather than aversion; the latter asks how quickly a respondent prefers to decide about purchases, not objectively recorded speed. To assess empirical separation, the retained six-indicator status/agency CFA is extended with the two ordinal response variables. The unrestricted model regresses both additional responses on both factors and permits their residual covariance. An alternative constrains their status paths and residual covariance to zero, treating risk and speed as additional reflective indicators of agency. The unrestricted model and restricted model use identical observed moments, making the three-constraint robust scaled difference test meaningful.

The separate-response model provides better fit than the expanded agency-indicator model: scaled $\chi^2(16) = 44.06$, $p < .001$, scaled CFI = .969, RMSEA = .072, robust CFI = .959, robust RMSEA = .073, SRMR = .047, versus scaled $\chi^2(19) = 84.55$, $p < .001$, scaled CFI = .927, RMSEA = .101, robust CFI = .911, robust RMSEA = .099, SRMR = .073. The robust scaled difference test rejects the expanded agency-indicator restriction, $\Delta\chi^2(3) = 28.64$, $p < .001$. The unrestricted model still exhibits nontrivial approximate misfit, so the evidence supports provisional construct separation rather than definitive validation. Table 15 reports the model-implied correlations and the direct contrast of agency’s associations with risk willingness and decision speed.

**Table 15**

*Model-implied correlations and a contrasting association in the extended ordinal measurement model*

| Relationship | $r$ | $\Delta r$ | Robust SE | 95% CI | $p$ |
|---|---|---|---|---|---|
| Agency with risk willingness | .368 | — | .054 | [.262, .475] | < .001 |
| Agency with decision speed | .048 | — | .059 | [−.068, .165] | .418 |
| Status with risk willingness | .191 | — | .058 | [.076, .305] | .001 |
| Status with decision speed | .171 | — | .058 | [.057, .286] | .003 |
| Risk willingness with speed | .252 | — | .050 | [.155, .349] | < .001 |
| Agency–risk minus agency–speed | — | .320 | .066 | [.191, .450] | < .001 |

*Note. $N = 338$. $r$ = model-implied correlation coefficient; $\Delta r$ = difference between dependent correlations (last row). Correlations concern factors and unit-variance ordinal-item responses. SE = robust standard error; CI = confidence interval. Intervals use the robust delta method; SE, CI, and $p$ refer to the statistic reported in each row. Em dashes indicate not applicable. All $p$-values are nominal.*

As shown in Table 15, perceived agency is positively associated with risk willingness ($r = .368$) but shows little evidence of a relationship with preferred speed ($r = .048$). The difference between these correlations is .320 (95% CI [.191, .450], $p < .001$). Risk willingness and speed are modestly related ($r = .252$). These patterns suggest that feeling capable and being willing to take risks are related but not interchangeable; perceived competence and preferring a quick purchase decision are not demonstrably associated here. Measurement error of the single items cannot be separated from their latent responses, and HTMT is not defined for an isolated single-item construct (Henseler et al., 2015). These constraints rule out a strong claim of three fully validated constructs.

In the additional conditional sensitivity summarized in Table 14, including both risk willingness and decision speed in both factor equations and the haggling equation retains positive status ($\beta = .232$, 95% CI [.121, .344]; unstandardized-path $p < .001$), agency ($\beta = .179$, 95% CI [.046, .312]; $p = .007$), and coupon importance ($\beta = .163$, 95% CI [.057, .270]; $p = .003$) coefficients. Neither risk willingness ($\beta = .062$, $p = .308$) nor speed ($\beta = .028$, $p = .618$) demonstrates a unique nominal association with haggling. This is further evidence that agency is not simply a substitute for risk willingness or preferred speed. It does not exclude indirect relationships or establish causal ordering.

## 9.2 Focused moderation by income and weighted purchase experience

The first-stage conditional WLSMV model (without haggling) fits the six indicators with scaled $\chi^2(64) = 84.80$, $p = .042$, scaled CFI = .977, RMSEA = .031 and SRMR = .023. Both the additive and interaction likelihood models converge. Estimates of all four interaction slopes vary by less than .001 across 16–36 quadrature nodes per dimension. Of 250 bootstrap attempts, 245 are usable (98.0%): three WLSMV measurement fits fail following problems with the asymptotic weight matrix, and two resamples omit the highest observed response category of an indicator and are excluded because the four-threshold specification cannot be recovered. The resulting bootstrap inference is conditional on successful fits. Table 16 reports the four interaction estimates, their bootstrap standard errors and percentile intervals, and the nominal and false-discovery-adjusted tests.

**Table 16**
*Selective two-stage latent-by-observed moderation analysis*

| Interaction | B | Bootstrap SE | 95% percentile CI | p | q |
|---|---:|---:|---:|---:|---:|
| Status × income | .087 | .085 | [−.048, .264] | .309 | .618 |
| Agency × income | −.065 | .089 | [−.247, .082] | .469 | .625 |
| Status × experience | .035 | .086 | [−.149, .203] | .683 | .683 |
| Agency × experience | −.087 | .076 | [−.236, .068] | .248 | .618 |

*Note.* B is the unstandardized probit interaction in the outcome residual-scale metric, with latent factors in residual-SD units and observed moderator scores standardized. All four interactions enter simultaneously with their corresponding main effects and all 14 observed predictors. SE and percentile CI use 245 paired-case bootstrap estimates; p = two-sided bootstrap-SE Wald test, q = BH-adjusted p across four terms. These are neither standardized WLSMV path coefficients nor odds ratios.

As Table 16 shows, none of the four individual interaction intervals excludes zero, and none of the Wald tests is significant even before correction. Thus, the estimates do not provide reliable evidence that income or purchasing experience changes either psychological association. The joint bootstrap covariance-based Wald test is $\chi^2(4) = 4.84$, $p = .304$. The two income products jointly yield $\chi^2(2) = 1.44$, $p = .487$, and the two experience products $\chi^2(2) = 1.36$, $p = .507$; all remain nonsignificant after Holm correction. Although inclusion of the four terms increases the conditional log likelihood from −493.60 to −491.28, this is a descriptive fit comparison within a two-stage model, not a formal likelihood-ratio test. The data do not support replacing the additive WLSMV specification with a more complex moderated model. Wide intervals preclude concluding that the psychological associations are invariant across income or experience levels.

## 9.3 Practical magnitude: predicted probability of frequent haggling

The additive adjusted WLSMV model is used for probability scenarios because the interaction evidence does not justify additional complexity. Figure 5 presents the nine combinations of latent status and agency levels; all estimates are averaged over the observed 14-covariate distribution with the specified factors fixed. For comparison, Table 1 shows that 29.3% of the observed sample reports somewhat or definitely frequent haggling. Table 17 quantifies the profile differences implied by Figure 5 in percentage points and provides additional coupon, income and purchase-experience contrasts.

**Figure 5**
*Estimated probability of frequent haggling across latent consumer profiles*

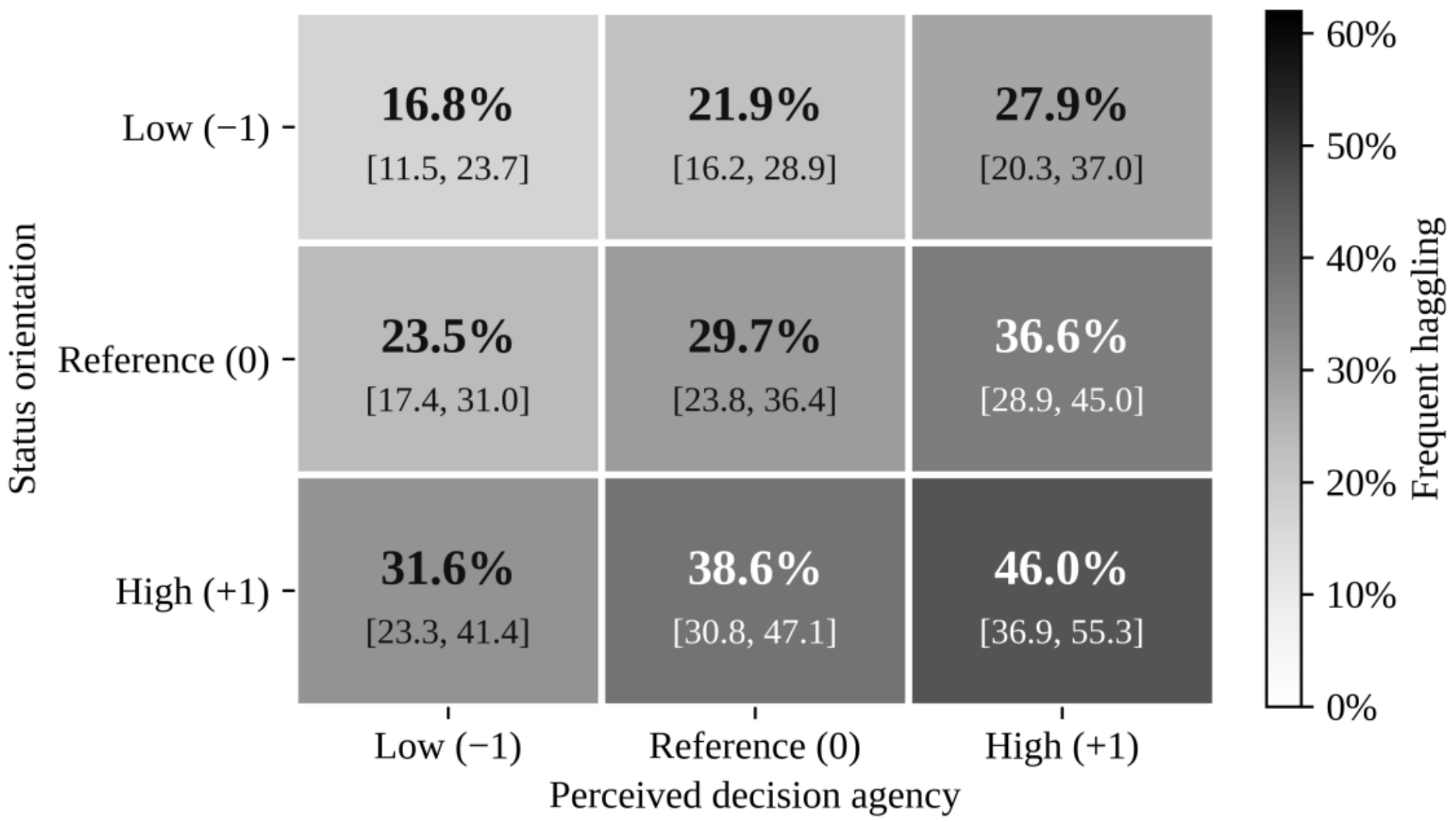

*Note.* Percentages represent $P(\text{haggling response} \geq 4)$. Brackets contain robust delta-method 95% confidence intervals in percentage units. Status and agency are fixed at −1, 0, or +1 conditional residual-SD units; the observed covariates retain their observed joint distribution. Zero is a reference factor value, not the marginal factor mean. These are in-sample model-implied scenarios, not externally validated individual forecasts.

**Table 17**
*Sample-standardized probability contrasts for frequent haggling*

| Contrast | From | To | Δ pp | 95% CI (pp) |
| --- | ---: | ---: | ---: | ---: |
| Status: low to high; agency 0 | 21.9% | 38.6% | +16.7 | [8.9, 24.5] |
| Agency: low to high; status 0 | 23.5% | 36.6% | +13.0 | [4.8, 21.2] |
| Both low to both high | 16.8% | 46.0% | +29.2 | [19.1, 39.4] |
| Coupon rating: 2 to 4 | 17.8% | 28.4% | +10.5 | [4.3, 16.8] |
| Income: < $30k to ≥ $70k | 36.2% | 19.4% | -16.8 | [-28.4, -5.2] |
| Purchase experience: 25 to 60 | 26.2% | 33.1% | +6.8 | [0.9, 12.8] |

*Note.* pp = percentage points. Differences are second minus first scenario from the same model; intervals incorporate covariance across the two predictions using the robust WLSMV parameter covariance and delta method. For the final three contrasts, status and agency are fixed at zero; remaining covariates are averaged over the empirical distribution. Intervals are nominal, not multiple-comparison adjusted; contrasts are illustrative rather than causal. Income codes 1 and 4 represent the lowest and highest survey categories; 25 and 60 are the observed first and third quartiles of weighted purchase experience.

As illustrated in Figure 5 and quantified in Table 17, the low-status/low-agency profile has an estimated frequent-haggling probability of 16.8% (95% CI [11.5%, 23.7%]), compared with 46.0% (95% CI [36.9%, 55.3%]) for the high-status/high-agency profile. The contrast is 29.2 percentage points (95% CI [19.1, 39.4]). When the other latent factor is fixed to zero, the status contrast is 16.7 points, and the agency contrast 13.0 points. These point contrasts should not be interpreted as proof that status is more influential than agency. For observable response patterns, a respondent profile with all six psychological indicator ratings set to 2 implies 21.2% frequent haggling, versus 44.4% with all six set to 4, integrating latent uncertainty and averaging across the observed covariates. These latter estimates are descriptive; the full probability tables are available in the reproducibility archive.

The final three contrasts in Table 17 provide additional economic and demographic context. A coupon rating of 4 rather than 2 is associated with a 10.5-point difference, while the highest income category has a 16.8-point lower estimated probability than the lowest when fixed latent levels and other covariates are considered. A purchasing-experience contrast from the first to third quartile yields 6.8 points. The latter is a nominal descriptive contrast, and its direct standardized slope did not survive the earlier 16-path false discovery adjustment. The income association should not be interpreted as an effect of raising income, nor used to infer an unobserved individual’s preferences. The modest held-out score improvements and calibration discrepancies further constrain application of these model-implied probabilities.

## 9.4 Theoretical contribution and discussion

The principal contribution is a more differentiated explanation of negotiation frequency within a common survey. Symbolic consumption orientation and general perceived decision agency are statistically distinguishable, and each retains a unique positive conditional association with haggling. Coupon importance adds an economic-attitude association under WLSMV. This is compatible with the literature on bargaining as a participative experience (Dawra et al., 2015; Ramón-Jerónimo et al., 2024; Kwon & Kwon, 2026) and nonfinancial rewards associated with obtaining a deal (Jones et al., 1997; Schindler, 1998), while acknowledging that the present survey does not measure hedonic fulfillment, bargaining self-efficacy, actual status gains, or discounts. The results add a quantitative comparison of observable correlates, not a test of the precise motivational mechanism.

The strongest empirical pattern is not that economics do not matter; it is that psychological orientations add information beyond economic attitudes. Status orientation is particularly robust across the latent probit, composite ordinal logit and scored-outcome HC3 analyses. The association with decision agency is strengthened by modelling measurement error, and coupon interest is distinguishable from broad price importance and saving interest. The disagreement between the joint economic block across methods is informative: conclusions about economic relevance are sensitive to whether we model the latent constructs or use equal-weighted scores. The paper should therefore retain both economic and psychological perspectives rather than privileging a single post hoc narrative. The four selective moderation tests do not support adding interaction terms; moreover, the separate treatment of risk willingness and decision speed strengthens the interpretation of perceived agency without suggesting independently validated multi-item constructs.

The theoretical boundary is equally important: reported negotiation frequency jointly reflects inclination and exposure to situations in which bargaining is possible. Purchase experience and region are imperfect adjustment variables for exposure. Because the survey does not distinguish online and offline negotiations, seller invitation, types of goods, social audiences, bargaining success or price reductions, the effect of these contextual factors remains unknown. This motivates a subsequent study with observed negotiation opportunities, rather than a causal interpretation of the present standardized coefficients.

## 9.5 Managerial implications

The findings have several managerial implications for retailers in environments characterized by discretionary pricing, price matching, and negotiated transactions. Positive associations between status orientation, perceived decision agency, and haggling frequency suggest that consumers’ engagement in price negotiation may reflect psychological and experiential dimensions of purchasing, in addition to monetary considerations. Retailers may therefore benefit from offering structured opportunities for consumers to participate in price determination, particularly in sectors involving high-involvement purchases, such as automotive sales, furniture, electronics, and luxury goods.

From a customer experience perspective, retailers should consider developing sales practices that respond to consumers’ desire for autonomy, competence, and recognition. Consumers’ perceived control over purchasing decisions may be enhanced through transparent price-matching policies, flexible product bundles, clearly communicated negotiation parameters, and opportunities to discuss alternative offers. Training sales personnel to view negotiation requests as opportunities for customer engagement and relationship development, rather than exclusively as challenges to price integrity, may also be valuable.

The positive association between coupon importance and haggling frequency further suggests that promotional responsiveness may coexist with negotiation propensity. Retailers could therefore evaluate integrating conventional promotional strategies with structured negotiation opportunities, allowing consumers to pursue economic benefits through multiple purchasing mechanisms. By accommodating heterogeneous consumer preferences, such approaches may preserve pricing consistency and managerial control over concessions.

The findings also suggest implications for customer retention and competitive differentiation. In predominantly fixed-price environments, retailers could provide alternative mechanisms for consumers to exercise purchasing agency, such as personalized product configurations, transparent price comparisons, loyalty rewards, and accessible price-adjustment procedures. Without requiring conventional interpersonal bargaining, these practices may create opportunities for consumer participation.

Finally, transparency, consistency, and procedural fairness should guide implementation. The findings are exploratory, and cross-validation showed only modest predictive improvements; therefore, the estimated relationships should not be used to classify individual consumers or justify discriminatory pricing practices. Instead, retailers could use controlled pilot programs to evaluate negotiation-oriented initiatives and assess their effects on customer satisfaction, conversion rates, retention, realized margins, and perceived fairness.

# 10. Limitations

Several limitations should inform interpretation of the findings. First, generalizability is constrained by the nonprobability sampling procedure, recruitment through an online platform, and unmeasured exposure to retail negotiation opportunities. Rigorous respondent screening, data reconciliation, and sensitivity analyses improved data integrity, but selection and response biases may still be present. Nevertheless, the principal associations remained consistent across alternative model specifications, supporting their within-sample robustness and potential relevance to comparable retail settings.

Second, haggling frequency was assessed through a single ordinal self-report item, rather than through observations of negotiation behavior, bargaining success, or realized savings. Measures of status orientation and perceived decision agency came from an existing survey and were not validated negotiation-specific instruments. Further investigation is warranted because decision agency showed borderline convergent validity, while the proposed reflective economic-attitudes construct had inadequate measurement properties. In addition, measurement reliability and content validity are difficult to assess for risk willingness and decision speed, as each was measured using a single item.

Third, causal inference is not possible because of the cross-sectional research design. The estimated relationships may also be influenced by common-source variance, reverse associations, and omitted contextual variables. Although ordinal indicators can be accommodated by WLSMV estimation, this approach depends on distributional assumptions about underlying latent responses. The adjusted structural model showed favorable approximate fit, but exact fit was rejected ($p = .037$). Additional caution is warranted because certain robust fit indices were unavailable and one sensitivity specification produced a rank-deficient moment covariance matrix.

Fourth, the moderation analyses should be regarded as exploratory because interaction estimates are imprecise, moderation is assumed to be linear across ordered income categories, and measurement invariance across moderator strata has not been established. Although usable estimates were obtained from 245 of 250 bootstrap resamples, nonsignificant interactions do not provide definitive evidence that relationships are uniform across consumer segments.

Finally, this study is a secondary analysis of survey data used in earlier research (Berry, 2025a, 2025b, 2026). While the present investigation advances a distinct theoretical framework, the same sample informed the initial selection of constructs and development of the model. Confidence in the findings is strengthened by robustness testing and repeated cross-validation, but these procedures do not amount to independent replication or fully eliminate potential model-selection optimism. Likewise, the estimated haggling probabilities are sample-standardized conditional scenarios, not externally validated individual predictions.

Collectively, these limitations delineate the scope of the study’s contribution rather than diminish its theoretical relevance. The convergence of findings across complementary analytical approaches provides a foundation for further investigation using independently recruited samples, validated negotiation-specific instruments, and observed consumer behavior in retail settings.

## 11. Directions for future research

The present framework should be extended through preregistered studies with independently recruited samples that distinguish negotiation opportunities, initiation, motivations, strategies, and outcomes. Construct validity could be strengthened by incorporating validated measures of status consumption, consumer self-confidence, negotiation self-efficacy, price consciousness, deal proneness, and perceived social costs, while also distinguishing economic benefits from the experiential value of bargaining. To clarify the causal mechanisms underlying haggling behavior, researchers could experimentally manipulate negotiation opportunities, retail environments, and concession values. Such studies could examine, in particular, whether perceived decision agency precedes negotiation or develops through successful bargaining experiences. Greater demographic and retail coverage would enable assessments of measurement invariance, predictive calibration, and external validity across consumer segments and pricing environments. Finally, future studies should test whether transparent negotiation policies and standardized price-matching practices improve consumer satisfaction, transaction outcomes, and perceived fairness without introducing inequitable treatment across consumer groups.

## Appendix A. Initial correlation-moment and composite-score sensitivity results

These results were reported in the initial exploratory draft and are retained for traceability. They are based on the same reconciled survey, not an independent validation dataset. Table A1 documents residual fit in the initial ULS correlation-moment models; Table A2 reports their standardized structural associations and latent-response $R^2$.

**Table A1**
*Initial ULS correlation-moment fit of the measurement and structural models*

| Model | Items | Residual df | RMS residual | Max $\lvert$resid.$\rvert$ |
|---|---:|---:|---:|---:|
| 3-factor measurement | 9 | 24 | .090 | .244 |
| 2-factor measurement | 6 | 8 | .044 | .111 |
| 3-factor structural | 10 | 30 | .084 | .250 |
| 2-factor structural | 7 | 12 | .041 | .114 |

*Note.* The measurement models use different item sets, so residual fit indices are not formal nested tests. Three-factor measurement and structural fits illustrate the rejected economic latent factor.

**Table A2**
*Initial ULS standardized associations with the latent haggling response*

| Predictor | Two-factor $\beta$ [95% CI] | Three-factor $\beta$ [95% CI] |
|---|---:|---:|
| Status orientation | 0.247 [0.117, 0.376] | 0.270 [0.113, 0.419] |
| Decision agency | 0.164 [0.019, 0.285] | 0.136 [-0.049, 0.326] |
| Economic attitudes | — | 0.065 [-0.165, 0.283] |
| Latent-response $R^2$ | 0.101 [0.038, 0.205] | 0.105 [0.043, 0.231] |

*Note.* Unadjusted for covariates; $\beta$ is standardized on latent-response scale, not an odds ratio or effect of an intervention.

The earlier ULS implementation re-estimated polychoric correlations and model parameters in 500 participant bootstrap samples. All 500 converged numerically; in 90 resamples (18%), at least one loading reached a parameter bound in at least one model. Table A2 shows positive unadjusted two-factor ULS associations for status ($\beta = .247$, 95% CI [.117, .376]) and perceived agency ($\beta = .164$, 95% CI [.019, .285]), with latent-response $R^2 = .101$. In the three-factor alternative, the agency and economic-attitude intervals include zero; latent-response $R^2$ increases only descriptively to .105. These results provide historical context for the subsequent WLSMV analysis, not a basis for selecting a model solely on individual slope significance. The bootstrap and WLSMV results use the same respondents and do not provide independent validation.

The ULS fit used off-diagonal polychoric correlations, fixed latent variances to one and did not provide mean- and variance-adjusted global fit tests. Table A1 shows lower descriptive RMS residuals for the retained two-factor measurement and structural models (.044 and .041) than for the corresponding three-factor models (.090 and .084). Because the item sets differ, these are descriptive comparisons rather than formal nested model tests; WLSMV is the primary ordinal structural method in the revised manuscript. Table A3 extends the within-sample sensitivity assessment to the focal composite-score proportional-odds associations.

**Table A3**

*Sensitivity of focal composite-score proportional-odds associations*

| Specification | N | Status OR [95% CI] | Agency OR [95% CI] |
| --- | ---: | ---: | ---: |
| Primary | 338 | 1.49 [1.19, 1.87] | 1.38 [1.09, 1.75] |
| ID agreement only | 314 | 1.50 [1.18, 1.93] | 1.43 [1.11, 1.84] |
| Female/male + gender | 337 | 1.47 [1.16, 1.85] | 1.35 [1.06, 1.72] |
| Four-item status | 338 | 1.43 [1.14, 1.79] | 1.38 [1.09, 1.75] |
| Purchase breadth | 338 | 1.52 [1.20, 1.92] | 1.38 [1.09, 1.75] |
| Categorical demographics | 338 | 1.56 [1.22, 2.00] | 1.39 [1.07, 1.79] |
| Add risk willingness and speed | 338 | 1.46 [1.17, 1.84] | 1.32 [1.05, 1.67] |

*Note.* All sensitivity estimates are exploratory, nominal intervals, no adjustment for sensitivity comparisons. Four-item status adds wearing brand names. Purchase breadth substitutes unweighted category count. Categorical demographics uses age, income and education indicators; risk willingness is higher willingness, not aversion.

As Table A3 shows, status orientation remains positively associated in every tested variant (ORs approximately 1.43–1.56), while the agency association is smaller (approximately 1.32–1.43) and nominal intervals exclude one. The ID-agreement sensitivity and alternative purchase scoring reduce concern that the findings reflect earlier reconciliation or the investigator’s weight assignment. The additional willingness and decision-speed adjustment leaves both associations positive; risk willingness is nominally nonsignificant ($p = .071$) and speed $p = .776$. These analyses do not establish causation or independence from omitted bargaining opportunity.